\documentclass[9pt,twocolumn,twoside]{pnas-new} % remove preprint
\articletype{CLASSIFICATION}%%%% Article topic/classification

\templatetype{pnasresearcharticle} % Choose template

\usepackage{amsmath,amsfonts}
\usepackage{graphicx}
\usepackage{bm}
\usepackage{xcolor}
\usepackage{hyperref}
\usepackage{multirow}
\usepackage{booktabs}

\usepackage{xr-hyper}      % must load BEFORE hyperref
\usepackage{hyperref}
\usepackage{multirow}
\usepackage{booktabs}
\newcommand{\mat}{\bm}

\renewcommand{\vec}{\bm}

\newdimen\arxivshift
\advance\oddsidemargin by \arxivshift
\advance\evensidemargin by \arxivshift
\pdfpagewidth=\dimexpr\paperwidth+\arxivshift\relax
\paperwidth=\pdfpagewidth
\begin{document}

\title{Community and hierarchy in directed networks}

% Use letters for affiliations, numbers to show equal authorship (if applicable) and to indicate the corresponding author
\author[1,2]{Maximilian Jerdee}
\author[1,3,4]{Elizabeth Bruch}
\author[1,2,4]{M. E. J. Newman}

\affil[1]{Santa Fe Institute, 1399 Hyde Park Rd., 87501, NM, USA}
\affil[2]{Department of Physics, University of Michigan, 48109, Michigan, USA}
\affil[3]{Department of Sociology, University of Michigan, 48109, Michigan, USA}
\affil[4]{Center for the Study of Complex Systems, University of Michigan, 48109, Michigan, USA}

% Please give the surname of the lead author for the running footer
\leadauthor{Jerdee}

% Please add a significance statement to explain the relevance of your work

\significancestatement{We study community structure and hierarchy in networks, two features that are usually studied separately but which can be significantly entwined: high-status individuals cluster together in high-status cliques; strong sports teams compete in strong leagues. Here we develop a model to quantify this alignment and use it to show that group membership accounts for more than half of rank variation in networks of sports competition, scientific citations, and school friendships. Whether rank differences fall between groups or within them is a central question in theories of inequality and system stability, and our model measures this share directly. Exploiting the link between communities and hierarchy also sharpens our ability to estimate both and improves predictions of future outcomes.}

% Please include corresponding author, author contribution and author declaration information
% \authorcontributions{Please provide details of author contributions here.}
\correspondingauthor{\textsuperscript{2}To whom correspondence should be addressed. E-mail: \href{mailto:mjerdee@santafe.edu}{mjerdee@santafe.edu}}

% At least three keywords are required at submission. Please provide three to five keywords, separated by the pipe symbol.

\begin{abstract}
Many networks, such as social networks, ecological and engineered networks, and networks of competition in sports, combine a community structure of tightly knit groups and a hierarchical structure in which higher-ranked nodes routinely prevail over lower-ranked ones. These two dimensions are often linked, with some groups systematically outranking others. We introduce a model that jointly infers groups, rankings, and the strength of their alignment, and use it to analyze a variety of networks, revealing a range of behaviors. At one extreme, group and rank are independent and each group spans the full range of the hierarchy. At the other, group and rank are perfectly aligned. We quantify a network’s position on this spectrum with an alignment coefficient that measures the fraction of rank variance that lies between groups rather than within them. Applying this approach to various empirical networks, we find for example that 67\% of the variance in a journal's prestige can be attributed to its subject area, 63\% of the variance in a football team's strength can be attributed to the league it plays in, and more than half of the variance in high-school students’ social status can be attributed to the friendship groups they belong to. In benchmark tests our model also gives improved performance in recovering planted groups and in predicting the outcomes of future contests.
\end{abstract}

\dates{This manuscript was compiled on \today}
\doi{\url{www.pnas.org/cgi/doi/10.1073/pnas.XXXXXXXXXX}}

\maketitle
\thispagestyle{firststyle}
\ifthenelse{\boolean{shortarticle}}{\ifthenelse{\boolean{singlecolumn}}{\abscontentformatted}{\abscontent}}{}

\Firstpage

Many systems of scientific interest can be usefully represented as networks.  In this paper we consider large-scale structure in these networks---global patterns of organization that reveal themselves when we look at the network as a whole---and focus on two types of structure in particular, community and hierarchy. Communities are groups of nodes with dense internal connections, such as cliques of students in a high school~\citep{gonzalez2007}.  Hierarchies are patterns of superiority or dominance, such as the pattern of wins and losses in a sports league~\citep{langville2012}.  Each of these settings in fact displays both kinds of structure. High schools are cliquish, but they can also be hierarchical: American schools are often depicted with cheerleaders or athletic stars at the top of the social ladder and misfits at the bottom~\citep{shary2002}.  Similarly, international football has a clear hierarchy of team skill and achievement, but it also shows community structure along geographical lines since most matches are played between regional opponents~\citep{fifastatutes2024}. 

Well developed statistical tools exist for detecting both community structure and hierarchy in networks.  Inference methods based on the stochastic block model and its variants can identify meaningful groups of nodes in a network, the number of such groups, and relationships between them~\cite{HLL83,KN11a,RCRN17,Peixoto17}. 
Methods based on the Bradley–Terry model and related models can infer hierarchy, primarily by inspecting the directions of edges, assigning each node a score indicating its rank within the hierarchy~\cite{Zermelo29, BT52}.  These methods, however, treat community and hierarchy as separate and independent.  In this paper we consider how they interact.  To what extent, for example, do communities consist of nodes with similar rank.  That is, how much of the overall variation in rank lies between communities rather than within them? And how deep is the hierarchy within communities, and how deep is it between them? 

The idea of alignment between communities and hierarchies has been discussed in the literature previously and several potential mechanisms have been suggested. First, status could shape group membership: through the process known as \textit{social closure} high-status actors may associate preferentially \Parasplit % This command should be placed at the end of the first page % \Endparasplit if end of paragraph
with one another to form a closed community that excludes people below them~\citep{weber2019,parkin2018}.  Second, group membership can confer status: spotted hyenas, for example, form matrilineal groups in which offspring acquire a dominance rank just below that of their mother~\citep{strauss2019}; adopted offspring also acquire a rank similar to the mother who raised them~\citep{east2009}.  Third, a~common cause could produce both effects simultaneously: national soccer teams play most matches regionally, as we have said, but features of nations that affect team strength also vary by region~\citep{hoffmann2002}, so rank and community membership end up being correlated. 

Methods for jointly estimating network community and hierarchy have also been proposed previously~\citep{Peixoto22, SF25, SFD26}, but have made the stringent assumption that every member of a community shares the same rank and hence that community and rank are perfectly aligned.  In the work presented here we explicitly allow for the possibility that they may be less than perfectly aligned, or not aligned at all, and the extent of the alignment is itself a key point of interest.  We define a model in which network nodes have Bradley-Terry style rank scores but are also divided into groups, and the scores are a combination of a portion shared by all group members and portion that is characteristic of the individual.  Nodes in the same group therefore have a common standing by virtue of their group membership but also display variation around the common group center, and the balance between the two components measures the extent to which hierarchy or status can be attributed to individual characteristics versus group membership~\citep{JN24}.

We quantify this balance with an \emph{alignment coefficient}~$\alpha$ that measures the fraction of variance in rank accounted for by group identity. (This is equivalent to the intraclass correlation coefficient used in multilevel modeling, but estimated from inferred ranks within inferred groups.)  When $\alpha = 0$, rank does not depend on group membership at all: all groups have the same mean rank, and rank variation depends solely on the positions nodes occupy within their groups.  In this case the groups form parallel, independent hierarchies with no group ranked higher than any other on average.  Conversely, when $\alpha = 1$ all members of a group have the exact same rank, and variation in rank is driven entirely by differences in group averages.  This produces a ``caste-like'' structure in which a node's rank is completely determined by its group membership.

\begin{figure}%[tbhp]
\centering
\includegraphics[width=\linewidth]{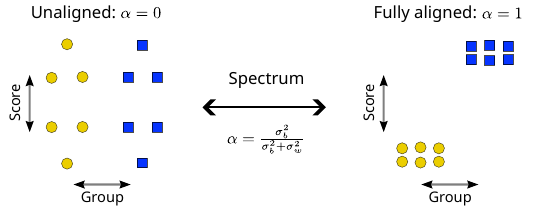}
\caption{Illustration of the network structures implied by minimum and maximum values of the alignment coefficient. On the left we show the ``parallel hierarchy'' archetype ($\alpha = 0$), where all groups span the full range of ranks.  On the right, the fully coupled ``caste-like'' archetype ($\alpha = 1$), where group membership completely determines rank. Our model reveals where real systems fall along this spectrum, as quantified by the intraclass correlation coefficient (ICC), the fraction of the variance in rank that is attributable to group membership.}
\label{fig:interaction-spectrum}
\end{figure}

Between these two extremes lies a spectrum of possibilities from parallel to caste-like hierarchies, as illustrated in Figure~\ref{fig:interaction-spectrum}.  By inferring alignment values from data, our approach allows us to identify where real networks reside on this spectrum.  As shown in the Results, we find evidence of significant group-rank coupling across a diverse range of networks, with community structure and hierarchy that are neither independent nor perfectly aligned.  Looking at international soccer competition, for example, we find communities of teams organized along regional lines and wide variation in inferred rank both within and between groups.  We find that the communities account for approximately 63\% of variance in team strength, meaning that group membership communicates substantial information about strength.  Moreover, our joint model can predict the outcomes of future matches with significantly better success than models based on hierarchy alone.

As another example, we apply our method to a network of citations between scientific journals, finding groups of journals that divide along roughly disciplinary lines and wide variation in rank between groups, with theoretical disciplines generally ranked higher than applied ones.  In this case about 67\% of journal rank is attributable to group membership.  We also study directed networks of friendship nominations among students in US high schools drawn from the National Longitudinal Study of Adolescent to Adult Health~\citep{AddHealth}.  We find that, on average, more than half of students' variation in social status can be accounted for by their group membership, suggesting that social standing and group identity are strongly related in these social systems.

% We also show via synthetic tests that our joint model can identify ground truth hierarchies and recover true group structure beyond the detectability threshold that limits community-only approaches like the stochastic block models~\citep{DKMZ11a, MNS15}.
  
In all three systems, group membership accounts for roughly half or more of the variation in rank. Treating community and hierarchy separately would miss this important aspect of network organization. Whether rank differences fall between or within groups is also thought to shape system stability in settings ranging from social inequality to food webs to power grids. We expand on this point in the discussion.

\section*{Methods}
Consider a network of~$m$ directed interactions or edges among~$n$ nodes, which we represent by an~$n \times n$ adjacency matrix~$\mat{A}$ whose entry~$A_{ij}$ counts the number of directed edges from node~$i$ to node~$j$ for~$i,j = 1\dots n$.  Since the network is directed, the adjacency matrix~$\mat{A}$ is in general asymmetric, and it is the violations of symmetry, $A_{ij} \ne A_{ji}$, that reveal hierarchical structure.  Community structure, on the other hand, is encoded in the positions of the edges, regardless of direction, which can be captured by an \emph{undirected} adjacency matrix~$\bar{\mat{A}}$ whose entries~$\bar{A}_{ij} = A_{ij} + A_{ji}$ count the total number of interactions between~$i$ and~$j$ in either direction.  Our generative model assumes that the edge positions represented by~$\bar{\mat{A}}$ depend on the communities while the directions in~$\mat{A}$ depend on the hierarchy.  In this section we first describe the community and hierarchy elements of the model separately, then how they are coupled together.

\subsection*{Community}
\begin{figure}%[tbhp]
\centering
\includegraphics[width=\linewidth]{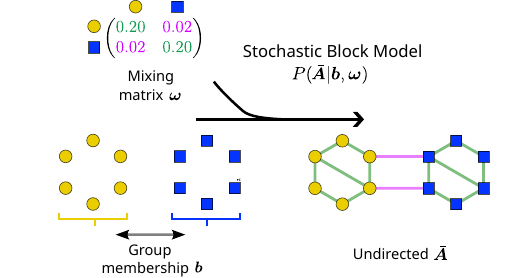}
    \caption{\textbf{Stochastic block model of community structure.} In the stochastic block model, nodes are divided into groups---two in this example, indicated by the yellow circles and blue squares~$\vec{b}$.  The mixing matrix~$\mat{\omega}$ specifies the average number of edges between each pair of nodes based on these groups, in this case 0.20 between nodes of the same group and 0.02 between those of different groups.}
\label{fig:community-generative}
\end{figure}

We model edge existence using the stochastic block model.  In this model the~$n$ network nodes are divided into~$q$ distinct groups or ``blocks,'' represented by an~$n$-vector of integers~$\vec{b}$ where $b_i = 1\ldots q$ denotes the group to which node~$i$ belongs.  Nodes connect to each other according to their group membership, parametrized by a~$q \times q$ symmetric mixing matrix~$\mat{\omega}$ whose entry~$\omega_{rs}$ gives the average number of edges between a node in group~$r$ and a node in group~$s$ for~$r,s = 1\ldots q$.  The actual edge counts are independent Poisson random variables $\bar{A}_{ij}~\sim~\text{Poisson}(\omega_{b_ib_j})$, giving an overall likelihood for $\bar{\mat{A}}$ of
\begin{align}
P(\bar{\mat{A}}|\vec{b},\mat{\omega}) = \prod_{i<j} \frac{\omega_{b_ib_j}^{\bar{A}_{ij}}e^{-\omega_{b_ib_j}}}{\bar{A}_{ij}!}. \label{eq:P-Abar-G-b-omega}
\end{align} 
Figure~\ref{fig:community-generative} illustrates the process.

This describes the model in its forward, or generative, direction.  In our calculations we use it in reverse to estimate the communities~$\vec{b}$ given the edge pattern~$\bar{\mat{A}}$, using Bayesian inference.  Assuming that the observed network was generated by the stochastic block model, we choose standard priors~$P(\vec{b})$ and~$P(\mat{\omega})$ to represent our initial assumptions~\cite{Peixoto17,RCRN17} and write the posterior distribution on the parameters as
\begin{align}
    P(\vec{b},\mat{\omega}|\bar{\mat{A}}) \propto P(\bar{\mat{A}}|\vec{b},\mat{\omega})P(\vec{b})P(\mat{\omega}).
\end{align}
We then integrate over the mixing matrix~$\mat{\omega}$ to get the marginal posterior $P(\vec{b}|\bar{\mat{A}}) = \int P(\vec{b},\mat{\omega}|\bar{\mat{A}})\>d\mat{\omega}$.  By sampling from this posterior using Markov chain Monte Carlo we can infer the number of groups and the group members, as well as the uncertainty on those inferences within the posterior landscape. 

A number of variants of the stochastic block model have been proposed and are in common use, such as degree-corrected and weighted variants~\cite{KN11a, Peixoto18b}, and these can alternatively be used to define community structure in our joint model.  We describe a number of such variants in the Supplemental Information, along with details on priors and sampling methods.

\subsection*{Hierarchy}
Once we have determined the positions of the edges based on the community structure, the directions of the edges are then determined based on the nodes’ positions in the hierarchy.  The hierarchy is parametrized by an $n$-vector~$\vec{s}$ of real elements~$s_i \in (-\infty,\infty)$ that represent a score or strength for each node~$i$.  The probability~$p_{ij}$ that node~$i$ wins an interaction with node~$j$ is then assumed to be a function of the difference of scores~$s_{ij} = s_i - s_j$.  Given the scores~$\vec{s}$ and the pattern of edges~$\bar{\mat{A}}$, this gives rise to a likelihood for the directions~$\mat{A}$
\begin{align}
    P(\mat{A}|\bar{\mat{A}}, \vec{s}) = \prod_{i < j} \binom{\bar{A}_{ij}}{A_{ij}} p_{ij}^{A_{ij}} p_{ji}^{A_{ji}}.
    \label{eq:P-A-given-Abar-s}
\end{align}

\begin{figure}[b!]
\centering
\includegraphics[width=\linewidth]{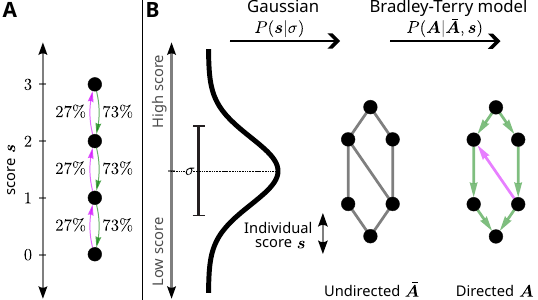}
\caption{\textbf{Bradley-Terry model of hierarchy.} (A)~In the Bradley-Terry model, each node is assigned a rank score and a score difference of 1 implies that the higher ranked node wins~$73\%$ of the time.  Larger score differences produce more decisive results. (B)~Nodes have scores~$\vec{s}$ drawn from a Gaussian prior distribution of width~$\sigma/\sqrt{2}$ so two nodes typically differ by the depth~$\sigma$. Given undirected edges~$\bar{\mat{A}}$, the Bradley-Terry model uses score differences to probabilistically model edge directions~$\mat{A}$: colored green in this figure when the higher node wins and magenta when the lower node does (despite the odds).}
\label{fig:hierarchy-generative}
\end{figure}

In this paper we make the standard assumption that the win probability~$p_{ij}$ is a logistic function of the score difference, as in the widely used Bradley-Terry model~\cite{Zermelo29, BT52, HTF25}:
\begin{align}
    p_{ij} = \frac{1}{1 + e^{-s_{ij}}} = \frac{1}{1 + e^{-(s_i - s_j)}}.
\end{align}
This choice has a number of nice properties.  If nodes~$i$ and~$j$ are equally matched, so that $s_i = s_j$, then the win probability is exactly a half, as one would expect.  If $i$ is much stronger than~$j$, so that $s_i \gg s_j$, the win probability tends to one, and if $i$ is much weaker than~$j$ the probability tends to zero.  And if~$i$ is one tier or level above~$j$, meaning $s_i - s_j = 1$, then $i$ wins with a fixed probability $p_{ij} = 1/(1+e^{-1}) \simeq 73\%$.  Score differences can be interpreted as the number of such tiers between nodes, as shown in Fig.~\ref{fig:hierarchy-generative}A, and increasing disparities produce more and more predictable wins for the favored node.

The variation in scores over the entire population tells us how many levels there are in all, a measure of the so-called \textit{depth of competition}~\cite{JN24}.  We formalize this concept by introducing a Gaussian prior on the individual scores of width~$\sigma/\sqrt{2}$, so that the prior on the complete vector~$\vec{s}$ is
\begin{align}
    P(\vec{s}|\sigma) = \prod_i \frac{1}{\sigma \sqrt{\pi}} \,e^{-s_i^2/\sigma^2}.
    \label{eq:P-s-given-sigma}
\end{align}
The difference~$s_i - s_j$ between any two individuals is then distributed a priori as a Gaussian of width~$\sigma$, so there are~$\sigma$ tiers between the average pair of nodes and we use this as our measure of the depth of competition. Figure~\ref{fig:hierarchy-generative}B demonstrates the generative process for the ranking model as scores~$\vec{s}$ are first drawn from the Gaussian prior, then these scores determine the edge directions.

By fitting the model to data using Markov chain Monte Carlo, we can infer the both the scores and the depth for an observed network, along with their uncertainties.  A number of further details of this approach are discussed in the Supplemental Information, including an extension of the model that allows for ties or draws in competition.

\subsection*{Interaction between community and hierarchy}
So far we have discussed how a node's group~$b_i$ influences which nodes it interacts with and how its score~$s_i$ informs the directions of those interactions.  In this section we introduce a joint model that describes the coupling between these two properties.

In the joint model we assume that the strength~$s_i$ of a node~$i$ is composed of two elements, a \emph{group score}~$g_r$ shared with all other nodes in its group~$r = b_i$ and a residual~$\epsilon_i$ that reflects the node's position within that group,
\begin{align}
    s_i = g_{b_i} + \epsilon_i.
    \label{eq:score-decomposition}
\end{align}
In this decomposition, the group scores~$\vec{g}$ represent common rank shared by all individuals in a group, while the residuals~$\vec{\epsilon}$ capture individual variation within groups. 

\begin{figure*}[b!]
\centering
\includegraphics[scale=1]{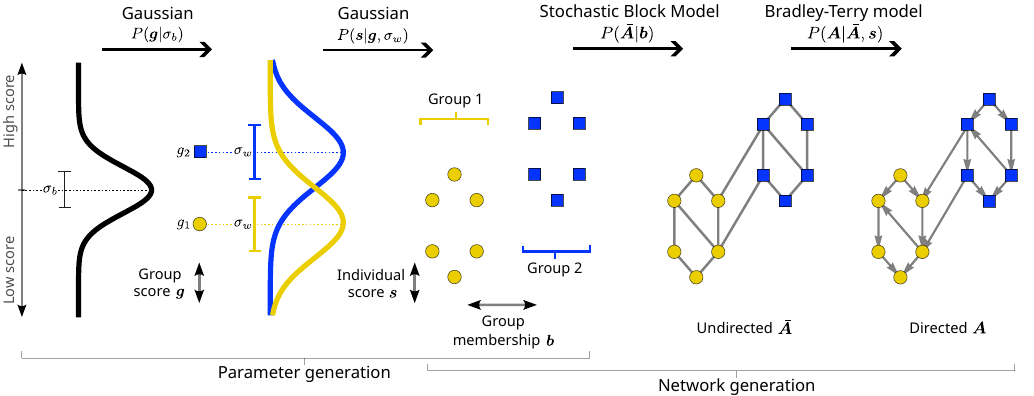}
\caption{\textbf{Joint model of community and hierarchy.}  Nodes are assigned to communities---two in this case, denoted by blue and yellow.  Vertical position of the nodes in the figure indicates node score, generated by the two step process where group scores~$g_1$ and~$g_2$ for the two groups are drawn from a Gaussian distribution of depth~$\sigma_b$ and then individual node offsets, drawn from a Gaussian with depth~$\sigma_w$, are added to these group scores.  In this case $g_1 < g_2$ and the blue squares have systematically higher scores than the yellow circles although not all blue squares rank above all yellow circles.  The groups~$\vec{b}$ then determine which edges~$\bar{\mat{A}}$ exist while the scores~$\vec{s}$ determine the directions~$\mat{A}$.}
\label{fig:full-generative}
\end{figure*}

Just as the prior on the scores, \eqref{eq:P-s-given-sigma}, quantifies the depth in the Bradley-Terry model, so in the present model each of the two score components has its own prior that captures their variation and influence.  We assume the group scores~$\vec{g}$ to follow a Gaussian distribution of width~$\sigma_b/\sqrt{2}$,
\begin{align}
    P(\vec{g}|\sigma_b) = \prod_{r=1}^q \frac{1}{\sigma_b \sqrt{\pi}} e^{-g_r^2/\sigma_b^2}, \label{eq:P-g-G-sigmaG}
\end{align}
while the residuals~$\vec{\epsilon}$ follow a Gaussian distribution of width~$\sigma_w/\sqrt{2}$, so that the total scores~$\vec{s}$ have shifted Gaussian priors
\begin{align}
    P(\vec{s}|\vec{g},\vec{b},\sigma_w) &= \prod_{i=1}^n \frac{1}{\sigma_w \sqrt{\pi}} e^{-(s_i-g_{b_i})^2/\sigma_w^2}. \label{eq:P-s-G-g-b-sigmaI}
\end{align}
We call~$\sigma_w$ the \emph{within-group depth} and~$\sigma_b$ the \emph{between-group depth} as they measure typical differences in these score components.  Figure~\ref{fig:full-generative} illustrates an example where differences in group score~$\vec{g}$ systematically raise one group over another, although there is enough variation within groups that the groups still overlap.

The decomposition of the scores into a group component and an individual component is reminiscent of a random intercept model, a type of multilevel statistical model commonly used in the social sciences to capture group effects, such as the extent to which students' test scores depend on which school they attend~\citep{SB12}.  In our case, each node's score is the sum of a random group effect with variance~$\frac12 \sigma_b^2$ and an individual effect with variance~$\frac12 \sigma_w^2$.  The total variance is the sum $\frac12(\sigma_b^2 + \sigma_w^2)$ and $\sigma_t = \sqrt{\sigma_b^2 + \sigma_w^2}$ measures the overall depth of the hierarchy.  

Borrowing an idea from multilevel models, we can also quantify the fraction of the variance that falls between groups using an intraclass correlation coefficient.  We call this fraction the \textit{alignment coefficient}, or simply the \emph{alignment} between groups and scores:
\begin{align}
\alpha = \frac{\sigma_b^2}{\sigma_b^2 + \sigma_w^2}.
\end{align}
The alignment takes values between zero and one, with values close to one indicating scores that are determined almost entirely by group membership and values close to zero indicating that group membership has little effect.

Thus the alignment interpolates between the limiting cases depicted in Fig.~\ref{fig:interaction-spectrum}: when $\alpha = 0$ we have parallel hierarchies, which corresponds to the treatment of community and hierarchy as independent aspects of network structure, and when $\alpha = 1$ we have a caste-like structure, which is the case studied in previous work that assumed group membership entirely determines ranking~\cite{Peixoto22,SF25,SFD26}.  By encompassing these limiting cases and the full range of possibilities in between, our model allows us to estimate where on the spectrum any specific network lies.

\subsection*{Monte Carlo sampling}
Collecting the model likelihoods and priors, we now obtain a joint posterior distribution over groups~$\vec{b}$, scores $\vec{s}$ and~$\vec{g}$, and the depth parameters~$\sigma_b$ and~$\sigma_w$:
\begin{align}
    &P(\vec{b},\vec{s},\vec{g},\sigma_w,\sigma_b|\mat{A}) \\
    & \quad\propto P(\mat{A}|\bar{\mat{A}},\vec{s})P(\vec{s}|\vec{g},\vec{b},\sigma_w)P(\vec{g}|\sigma_b)P(\sigma_w)P(\sigma_b) P(\vec{b}|\bar{\mat{A}}). \nonumber
\end{align}
We then integrate over the group scores~$\vec{g}$ to get the marginal posterior $P(\vec{b},\vec{s},\sigma_w,\sigma_b|\mat{A})$ and use this posterior to estimate the groups, scores, and depths for an observed network by Monte Carlo sampling.  In the independent case $\alpha = 0$, the values we find are exactly those that we would get by independently fitting the stochastic block model and Bradley-Terry model.  As the inferred coupling increases, however, the model starts to leverage the group-rank link.  For example, if a sports team plays in a high-level group that consists of strong teams, the model can infer that the team is likely itself strong without observing so many of its matches.  By making such connections, the joint model can recover underlying group and rank structure beyond what independent analyses can achieve.

\begin{figure}%[tbhp]
\centering
\includegraphics[width=\linewidth]{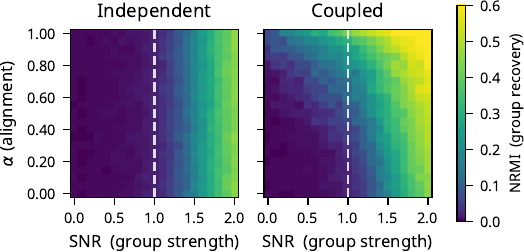}
\caption{\textbf{The coupled model recovers groups better than the independent model in synthetic tests.}  The two panels in this figure show the performance of the model with (right) and without (left) coupling between community and hierarchy, in terms of their ability to recover planted communities in computer-generated networks.  The vertical dashed line at signal-to-noise ratio (SNR)~1 in each plot indicates the detectability threshold below which no pure community model can recover group structure.  When group and rank are tightly coupled, the full model can take advantage of the hierarchy and partially recover groups beyond this threshold, as indicated by positive normalized reduced mutual information (NRMI)~\citep{JKN23}.}
\label{fig:synth-fig-main}
\end{figure}

\section*{Results}
In this section we give example applications of our methods to a range of networks, including both synthetic (i.e.,~computer-generated) examples and real-world examples from three different domains: a network of sports competition in international soccer, a network of citations between journals, and a set of networks of friendships among students in US high schools.

\subsection*{Synthetic tests} Figure~\ref{fig:synth-fig-main} shows a first demonstration of our methods using synthetic test networks.  In this test, we generate networks with known groups, ranks, and coupling by sampling from our joint model itself.  These simulated networks all share the same number of nodes, number of groups, and total hierarchical depth, but they vary in two other ways: first by the value of the alignment, the fraction of the variance that depends on group membership, and second by the strength of their community structure, as quantified by the signal-to-noise ratio (SNR) in the network.  It is provably impossible to recover groups in pure block model networks when their structural signature is too weak, below the detectability threshold $\text{SNR} < 1$~\citep{DKMZ11a,MNS15}.  In Fig.~\ref{fig:synth-fig-main}, however, we show that when alignment is high, so that groups and ranks are linked, the joint model can use hierarchical information to circumvent this limit and recover the group structure even in cases where it is impossible for the independent model to do so.  (Further details about the synthetic tests are given in the Supplemental Information, where we show that the joint model is also better at recovering the true node hierarchy than the pure hierarchy model.  We also describe the model's implementation, as well as its extension to multilayer contexts where community and hierarchy are driven by different types of interactions.)

\subsection*{International football}
\begin{figure*}[t!]
\centering
\includegraphics[scale=1]{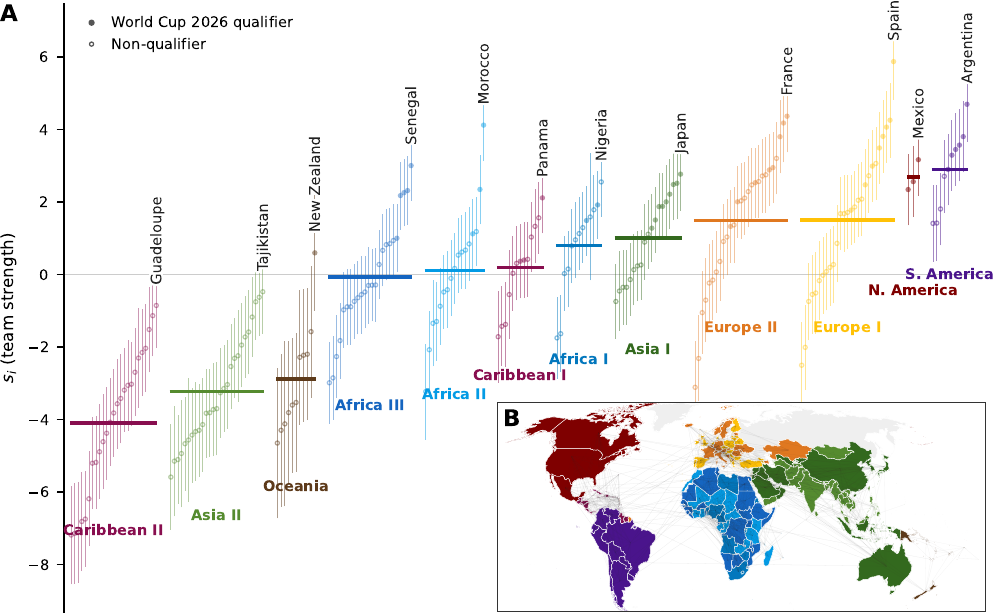}
\caption{\textbf{Groups and ranks of national football teams inferred from qualifying matches played in the run up to the 2026 World Cup.} (A)~Vertical position indicates team strength and error bars extend one posterior standard deviation above and below the mean. Horizontal bands and color indicate inferred groups, labeled by predominant region.  The overall hierarchy has a depth [and 90\% HDI] of~$\sigma_t = 4.33\ [3.21,\,5.46]$ score tiers, of which a variance fraction~$\alpha = 0.63\ [0.46,\,0.82]$ is attributable to group membership. (B)~World map of countries colored by inferred group, with the network overlayed.}
\label{fig:football-main}
\end{figure*}

Turning to real-world networks, for our first example we study men's international association football matches played in the qualifying rounds of the 2026 FIFA World Cup~\citep{Soccer}.  Our network consists of wins, losses, and draws in 2134 preliminary matches played between 215 national football teams to decide if and how they will compete in the main events of the World Cup.  When applied to this network, our model sorts the teams into 12 communities, which are organized along geographic lines as shown in Fig.~\ref{fig:football-main}.  Simultaneously, it finds a steep hierarchy of team strength, with a total depth of~$\sigma_t \simeq 4.33$ skill tiers.  We find an alignment coefficient of $\alpha = 0.63$, meaning that 63\% of the variance in rank is explained by group membership.  In our Bayesian analysis, the 90\% credible posterior interval (HDI) on the alignment is~$[0.46, 0.82]$, which firmly excludes the parallel hierarchy hypothesis $\alpha = 0$, strongly implying that rank and group membership are linked in this system. 

This link could have a variety of root causes.  The highest ranked group in our analysis consists exactly of the nine countries of the South American Football Confederation (CSF), the governing body of international football on the South American continent.  CSF is the oldest confederation in FIFA (the world governing body) and the nine countries share a long history and culture in the game.  Our model finds these countries to be consistently strong.  Other continents and confederations include teams with wider ranges of ability.  For example the model splits the Asian Football Confederation (AFC) into two skill tiers of higher- and lower-ranked teams.  This appears to be primarily the result of a tiered qualification structure, wherein low-ranked teams are excluded from the later qualification rounds and therefore have a distinctively different pattern in the opponents they play.

\begin{figure}%[tbhp]
\centering
\includegraphics[width=\linewidth]{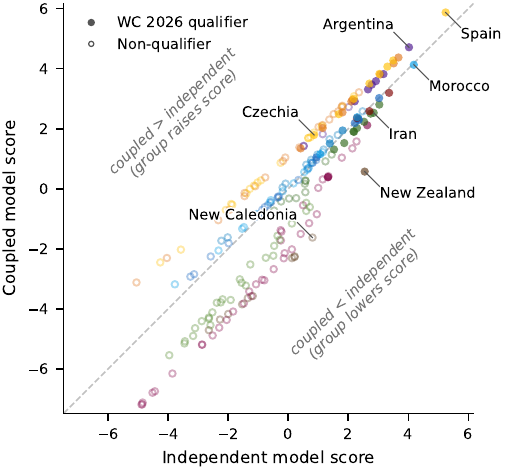}
\caption{\textbf{Differences in team strengths inferred using the independent (Bradley-Terry) model and the coupled model of this paper.}  New Caledonia and Czechia have similar score within the independent model but different scores in the coupled model because New Caledonia plays in a weak Oceanic group while Czechia plays in a strong European group.}
\label{fig:football-diffs}
\end{figure}

By modeling the link between rank and group membership, our approach not only provides a quantitative measure of alignment, it also sharpens our assessment of the underlying ranks and groups.  Figure~\ref{fig:football-diffs} compares the scores assigned by the standard, hierarchy-only Bradley-Terry model with those from our group-aware model, and we find that they differ considerably for many teams.  For example, the hierarchy-only model infers that New Caledonia and Czechia have similar strength, and so predicts that a match between them would be a toss-up.  The coupled model, on the other hand, recognizes that some teams play only weak opponents and demands stronger evidence before crediting such teams with high ability.  Thus in this case it penalizes New Caledonia for performing well only within the weak Oceanic region, and gives Czechia the benefit of the doubt for performing poorly against a stronger European cohort.  Accounting for these group effects, the coupled model places Czechia a full 3.5 score tiers above New Caledonia, giving it a 97\% chance of winning a direct contest.

To test whether the coupled model’s rankings do in fact improve predictions, we compare it with the independent model using cross-validation tests in which some matches are held out from the data set and we attempt to predict their outcomes using the model.  Considering the 1641 qualifying matches that resulted in a decisive outcome (i.e.,~not a draw), we find that leave-one-out cross-validation favors the coupled model in both accuracy (77.8\% vs.\ 77.2\%) and log-likelihood ($-0.446$ vs.\ $-0.457$; Table~\ref{tab:football_predictions}).  Because the coupled model differs only in incorporating the group component, this advantage reflects solely the payoff of exploiting the group-rank coupling.

As a blind test of our approach, we have also used it to predict the outcomes of the knockout matches that comprised the main event of the 2026 World Cup, none of which were used in fitting the model.  Of the 32 knockout matches, the teams favored by the coupled model won~25.  By comparison, the teams favored by the independent model won only~22.  Betting markets provide a different kind of benchmark: their predictions are based on human judgment rather than machine learning and incorporate a lot of information not included in our model, such as rosters, match-ups, and injuries~\citep{Pinnacle26}.  For the World Cup, the teams favored by the market won 24 of the 32 knockout matches, a slightly worse prediction than the coupled model, and the model also produces a higher log-likelihood on average than the market ($-0.429$ vs.\ $-0.483$).  With just 32 matches in the knockout rounds, these differences can only be suggestive, but they do demonstrate that a model using only match outcomes but allowing for group structure can have comparable performance to prediction methods that incorporate much richer information. 

\begin{figure*}[b!]
\centering
\includegraphics[scale=1]{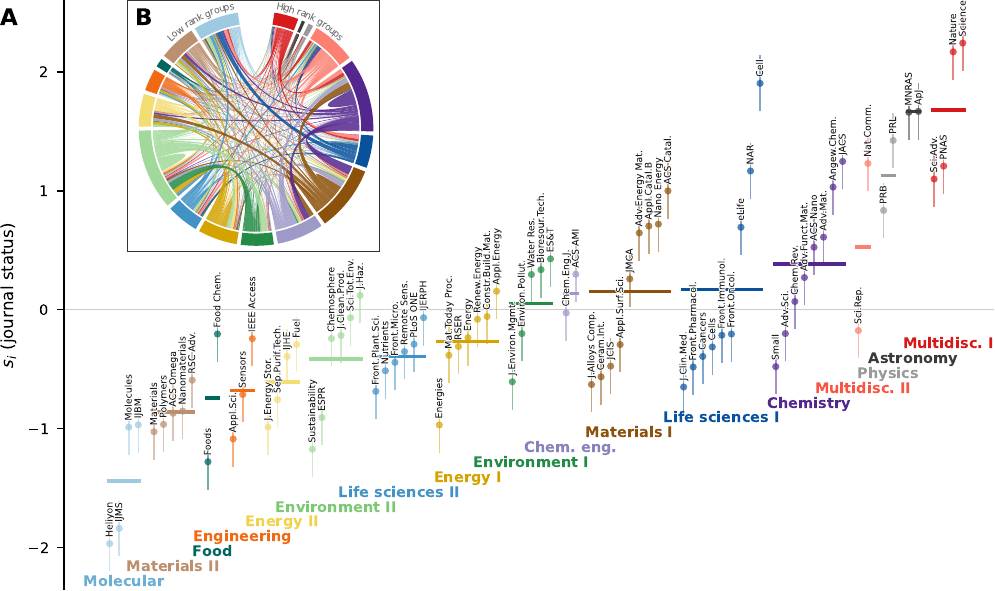}
\caption{\textbf{Groups and ranks of journals inferred from citation flows between them (2019--2023).}  (A)~80 journals plotted vertically by status and horizontally by group, with groups labeled by predominant discipline.  The hierarchy has overall depth~$\sigma_t = 1.46\ [1.10,\,1.78]$, of which a variance fraction~$\alpha = 0.67\ [0.50,\,0.83]$ is attributable to group membership.  (B)~Chord diagram of citation flows between inferred groups (colored as in A), ordered by rank clockwise from the top. Chords are colored by the group receiving citations, and their width represents citation volume. Lower ranked groups largely cite higher ranked groups and receive few citations in return.
}
\label{fig:journal-scores}
\end{figure*}

\begin{table}
\centering
\caption{Predictive performance of the coupled and independent models compared with betting market odds for the knockout matches in the main event of the 2026 World Cup, and leave-one-out cross-validation results on 1641 decisive qualifying matches, quantified by accuracy and mean log-likelihood.}
\begin{tabular}{lrrrr}
 & \multicolumn{2}{c}{Knockout ($m=32$)} & \multicolumn{2}{c}{LOO CV ($m=1641$)} \\
 & Accuracy & Log-lik. & Accuracy & Log-lik. \\
\midrule
Coupled      & \textbf{25/32} & \textbf{$-$0.429} & \textbf{77.8\%} & \textbf{$-$0.446} \\
Independent  & 22/32          & $-$0.490          & 77.2\%          & $-$0.457          \\
Betting market & 24/32          & $-$0.483          & ---             & ---               \\
\bottomrule
\end{tabular}
\label{tab:football_predictions}
\end{table}

\subsection*{Journal citations}
For our next example we consider a network of citations between scientific journals.  Journals vary in both discipline and prestige, and both are revealed in the citations exchanged between them~\cite{RB08,VCF16}.  Based on these citations, our model is able to group journals into subject-area categories and read status from the asymmetry of citation flows: if journal A often cites journal B but B rarely cites A, we infer that B outranks A, as if B beat A in a sports match.

We apply our model to data from 2019--2023 on citations among 80 highly-cited scientific journals of that period~\cite{OpenAlex2022}, finding 17 groups, mostly defined along disciplinary lines.  Figure~\ref{fig:journal-scores} shows the groups in the form of a chord diagram, along with the inferred ranks of the journals.  

The complete hierarchy has a total depth of $\sigma_t = 1.46$ tiers with a credible interval of $[1.10, 1.78]$. This means that a typical pair of journals is separated by a score difference of 1.46 and about four citations flow from the lower- to the higher-ranked journal for every one that flows in the reverse direction.  Groups and ranks are strongly aligned with an estimated $\alpha=0.67$, meaning 67\% of the variation in status is accounted for by group membership.  The credible interval is [0.50,\,0.83], firmly excluding the uncoupled case $\alpha=0$ and providing strong evidence of a coupling between community and hierarchy.

The highest ranked group in the network consists of leading multidisciplinary journals such as \textit{Science} and \textit{PNAS}, followed by groups of physics and astronomy journals.  Within groups, the ranges of inferred scores vary considerably.  Journals in the life sciences groups, for instance, have wide within-group variation, implying a steep hierarchy within those fields, whereas the astronomy and physics journals cluster more tightly, consistent with a pattern of greater reciprocal citation among them.  The lowest ranked groups are open-access journals.

The physics and astronomy journals have high status because journals in lower ranked groups cite them more than they are cited in return.  Stigler~\citep{stigler1994} has conjectured that more theoretical fields enjoy higher status than applied fields, describing it as an export of intellectual influence from theory to applications and interpreting ranks as ``export scores'' that quantify the phenomenon.  Our model extends this idea by allowing scores to cluster by field and by quantifying the overall alignment.

\begin{figure*}[t!]
\centering
\includegraphics[scale=1]{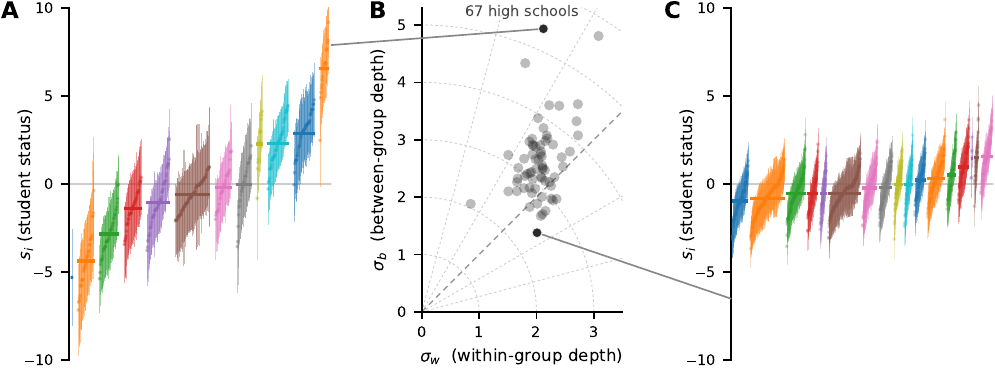}
\caption{\textbf{Groups and ranks in 67 US high schools.}
(A)~An 458 student school with ranks shown vertically and seven horizontal groups.  Overall depth is~$\sigma_t = 5.72\ [3.48,\,7.85]$, a variance fraction~$\alpha = 0.85\ [0.72,\,0.96]$ of which is attributable to social group.  (B)~Between-group depth~$\sigma_b$ vs.\ within-group depth~$\sigma_w$ across all 67 schools.  Circular contours of constant total depth~$\sigma_t$ and radial lines of constant~$\alpha$ are indicated with dashed lines.  The schools in panels A and C are highlighted.  (C)~A 1487 student school with similar within-group depth to panel~(A) but smaller between-group depth, resulting in lower overall stratification: $\sigma_t = 2.46\ [2.08,\,2.80]$, $\alpha = 0.33\ [0.16,\,0.49]$.}
\label{fig:schools}
\end{figure*}

\subsection*{Friendship nominations}
For our last example application we look at friendship networks of school students.  We study networks of friend nominations among students at 67 US high schools, taken from the National Longitudinal Study of Adolescent to Adult Health (the ``AddHealth'' study)~\citep{AddHealth}.  These networks consist of directed connections indicating which students identified which others as friends in surveys.  Although we might think of friendship as a mutual relationship, it turns out that about a third of the friendship nominations are not reciprocated.  We interpret these asymmetric relationships as evidence of status imbalance~\citep{HK88,BN13}: if student~A names student~B as a friend but B does not name~A, we infer that B holds higher social standing than A, as if B had beaten A in some kind of social contest.  If B does reciprocate and names~A, we interpret the contest as a tie, reflecting similar status between the two students. 

Our model identifies a clear hierarchy within these networks as well as significant community structure, groups of students who preferentially name each other as friends.  Figure~\ref{fig:schools}A shows an example of the group/hierarchy structure in a school of 458 students with 12 inferred groups.  Within each group the variation in rank is modest, with an average within-group depth of~$\sigma_w = 2.11$ tiers with credible interval~$[1.72, 2.50]$.  Between groups, by contrast, there is substantial variation, with a between-group depth of~$\sigma_b = 5.28\,[2.80, 7.58]$.  This results in an alignment of $0.85\ [0.72,\,0.96]$, meaning that the groups account for about 85\% of the total variation in student status, putting this school near the fully aligned end of the spectrum in Fig.~\ref{fig:interaction-spectrum} where rank is completely determined by group membership. 

Figure~\ref{fig:schools}C shows a contrasting school consisting of 1487 students in 16 inferred groups.  The variation in rank within groups is similar in this case to that of the smaller school, with a within-group depth of~$\sigma_w = 2.00\,[1.81, 2.19]$, but between-group variation is far less, with a between-group depth of only~$\sigma_b = 1.41\,[0.85, 1.92]$.  This means that $\alpha = 0.33\ [0.16,\,0.49]$ and the groups account for only 33\% of the total variation in rank, closer to the ``parallel hierarchy'' end of the spectrum in Fig.~\ref{fig:interaction-spectrum}. More details on these analyses are provided in the Supplemental Information, along with studies of hierarchy and community in animal social networks.

\section*{Discussion}
Community and hierarchy in networks are usually studied as separate features. In this paper we have introduced a model that allows us to infer both simultaneously and quantify the degree to which they are aligned.  We summarize the alignment with a single number, the share of rank variation that lies between groups rather than within them.  This alignment coefficient tells us the extent to which group members' ranks are tightly concentrated, so that group membership tells us about individual rank, or, conversely, whether group members span the full range of ranks, so that each group resembles the network as a whole.

We present three example applications of our model, to international football matches, citation networks, and friendship groups in high schools.  Across all three we observe a strong link between community and rank.  In previous work, sociologists and ecologists have separately theorized about how such a link could affect the stability of a system.  Engineers have gone one step further and explicitly incorporated this link into electricity market design.  In closing, we briefly discuss these ideas and how they relate to our work.

Sociologists have argued that that inequality has different consequences when it falls  between groups rather than within them.  In the former case, relationships between groups are impeded~\cite{blau1977a,blau1977b} and inequality can become more durable~\cite{tilly1998}.  Empirical evidence for this hypothesis, however, is based on groups defined externally by the analyst, for example based on race, gender, or citizenship, and on quantification of rank in terms of empirical attributes like income or occupation~\cite{blauschwartz1984,tomaskovicdevey2009,ridgeway1998}. Our framework, by contrast, uses groups and hierarchies inferred directly from actual interactions, and summarizes their alignment in a number that can be compared across contexts.  The two schools in Figure~\ref{fig:schools}, for instance, have within-group hierarchies of similar depth, yet group membership accounts for 85\% of the variation in status in one and 33\% in the other.

Ecologists make related arguments about food webs, but here a stronger link between rank and group implies less stability not more. In food webs rank corresponds to trophic level and communities are sets of species that feed mostly on one another.  These communities may form parallel pathways, mixing species from different trophic levels, or they may be stacked such that most interaction occurs among organisms at similar trophic levels~\cite{gauzens2015}. The latter implies a stronger link between community and rank, and it has been theorized that this makes the system more fragile~\cite{EskucheKeith2023,stouffer2011,rooney2006}, although this claim has not been empirically tested~\cite{EskucheKeith2023}. Our model offers a more direct way to quantify the coupling, facilitating systematic comparisons across food webs or related domains. 

Engineers have taken the community-hierarchy link further, incorporating it into system design.  Research on electrical grids, for instance, has explored ways of partitioning networks into communities whose members have complementary energy production and consumption profiles, with the aim of improving efficiency and resilience~\cite{XWWLHJL19, ZPP18}. 

In summary, networks can exhibit multiple forms of organization simultaneously, and how these forms intersect may be as consequential as their individual properties. The methods developed here provide a way to characterize such intersection, opening up new possibilities for studying its origins and consequences across a wide range of systems.

\matmethods{See Materials \& Methods section above.}

%\showmatmethods{} % Display the Materials and Methods section

\dataavail{Supplemental Information for this article is available
\href{https://www.maxjerdee.com/papers/community-hierarchy/Community_and_hierarchy_in_directed_networks_SI.pdf}{online}. The methods and algorithms described in this work are implemented in a Python/R/C++ package available for download at \url{https://github.com/maxjerdee/community-hierarchy}.  Apart from the AddHealth example~\cite{AddHealth}, copies of the data sets are also available in the same repository.}

\acknow{The authors thank Justin Weltz, Izabel Aguiar, and Brennan Klein for useful discussions.  This work was supported in part by the US National Science Foundation under grant DMS--2404617 (MEJN) and by computing resources provided by the Advanced Research Computing initiative at the University of Michigan.}

\showacknow{} % Display the acknowledgments section

\bibsplit[21]
%Use \bibsplit to split the references from the body of the text. Value "[3]" represents the number of reference in the left column (Note: Please avoid single column figures & tables on this page.)

\end{document}